\def\ii#1\ff{\textul{#1}}	

\def\bbsty#1#2#3{{\bf #1}, (#3) #2}	

\documentclass[psfig,amsmath,amssymb]{cimento}
\usepackage{graphicx}\usepackage{epsfig}
\usepackage{amsmath}\usepackage{amssymb}\usepackage{amsfonts}
\usepackage{bm}
\usepackage{exscale}
\usepackage{dcolumn}    
\usepackage{color}
\usepackage{soul}
\usepackage{ulem}
\shorttitle{Microscopic tracking of isospin currents and migration dynamics in HIC}
\title{Microscopic tracking of isospin currents and migration dynamics in heavy-ion collisions at Fermi energy} 
\author{
	P.~Napolitani\from{ins:x},	\atque
	G.-A.~Bocicorec\from{ins:x}}
\instlist{
	\inst{ins:x} Universit\'e Paris-Saclay, CNRS/IN2P3, IJCLab, 91405 Orsay, France}

\begin{document}

\maketitle

\begin{abstract}
Taking the system Ca+Ca at 35 AMeV as a reference, we build a microscopic simulation of neutron and proton currents characterising nuclear systems at Fermi energies.
In particular, we focus on the combination of collective and dissipative processes occurring at midrapidity, related to isospin transport and fluctuations, and triggered by a sudden density drop.
Along the neck, or the low-density thread of matter that forms at midrapidity, we track the evolution of fragment precursors, identified as mean-field ripples which might eventually emerge as individual nuclear fragments.
The Boltzmann-Langevin One Body approach is well adapted to track inhomogeneity growth in two-component fermionic systems, handling both collective motion and dissipative regimes.
For this analysis, we employ a specifically tailored new version of such model which adopts recent SAMi Skyrme interactions.
\end{abstract}

%
%
%
%
%
\section{Introduction}

%
%
\begin{figure}[]\begin{center}
	\includegraphics[angle=0, width=.95\textwidth]{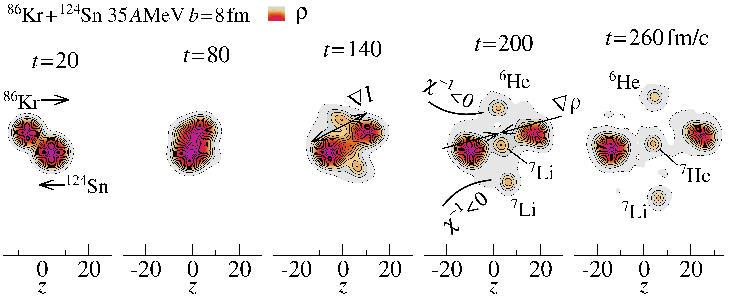}
\end{center}\caption
{
	Time evolution of the isoscalar density in the system $^{86}$Kr$+^{124}$Sn at 35$A$MeV and $b=8$ fm, displaying the competition of more mid-rapidity mechanisms. See text.
}
\label{fig1}
\end{figure}

This work presents a brief insight on a set of simulations performed with a newly improved version of the Boltzman-Langevin One Body (BLOB) transport model for the dynamics of heavy-ion collisions~\cite{Sorensen2024,Baran2005,Li2008}.
Among other transport theories for heavy-ion collisions~\cite{Wolter2022,Ono2006}, the BLOB model is a stochastic mean-field approach aimed at solving the Boltzmann-Langevin equation~\cite{Napolitani2013,Napolitani2017} in full phase space. 
This ensures that large-amplitude fluctuations~\cite{Colonna1994_a}, crucial to introduce instabilities and dissipative features, are handled while keeping an accurate description of the mean-field properties, fundamental to describe collective behaviour and currents of neutrons and protons streaming across the nuclear medium~\cite{Tsang2004,Lionti2005,Baran2005_bis,Baran2012,Colonna2017}.

The new BLOB approach, upgraded to include momentum-dependent interactions both at the mean-field level and in the residual contributions (i.e. two-body nucleon-nucleon collisions and fluctuations), is used as a microscopic neutron-current tracker to explore transport processes like isospin migration and diffusion.

In the nuclear medium, isospin processes are triggered in domains characterised by a neutron-to-proton asymmetry
$\eta=(\rho_n-\rho_p)/\rho \ne 0$ 
and where the neutron and proton chemical potentials are different 
$\mu_n\ne \mu_p$.
	The resulting asymmetry chemical potential $\mu_a = (\mu_n-\mu_p)/2$ determines the energetic preference for neutron versus proton transport, so that large positive values of $\mu_a$ indicate that neutron currents 
$\boldsymbol{j}_n = -\kappa\,\nabla\mu_n$
prevail over proton currents
$\boldsymbol{j}_p = -\kappa\,\nabla\mu_p$,
while large negative values induce the opposite effect.

Yet, owing to the dissipative character of heavy-ion collisions at Fermi energies, microscopic signatures become deeply entangled and can not be unambiguously connected to the properties of the equation of state of nuclear matter.
	The reason is that, at Fermi energies, all parts of the system (the so-called participant zone) exchange interactions for a large time span hosting several overlapping simultaneous mechanisms.

As an example, fig.~\ref{fig1} illustrates a BLOB simulation~\cite{Napolitani2026_a} of the system $^{86}$Kr$+^{124}$Sn at 35$A$MeV where more mechanisms, all affecting isospin properties, compete and overlap.
	In particular,  along the collision axis, diffusion, triggered by isospin gradients $\nabla I$, is followed by migration, triggered by density gradients $\nabla \rho$. Almost perpendicularly to the collision axis, a sideways emission process related to isospin distillation is triggered by fluctuations and mechanical instabilities (developing in presence of conditions of negative incompressibility $\chi^{-1}<0$).
 
To address such scenario, we need a suited modelling framework ensuring an accurate description of the mean field, which is the crucial requirement for extracting precise transport observables, and of the nucleon-nucleon correlations, which rule dissipation and constitute the major source of large-amplitude fluctuations.
	Since BLOB implements a strict treatment of Pauli blocking and of the phase-space occupancy, it is particularly adapted to handle pressure-related features like the migration process, which determines the isospin properties of the neck and the fragments produced in its rupture.
	Moreover, BLOB enables to track potential ripples, which are the precursors of possible nuclear fragments and clusters, in their thermodynamic environment~\cite{Napolitani2026_b}; it also allows to calculate local microscopic properties of the mean-field, like the asymmetry potentials.

\section{Investigating isospin properties in Ca$+$Ca at 35$A$MeV}

%
%
\begin{figure}[]\begin{center}
	\includegraphics[angle=0, width=.7\textwidth]{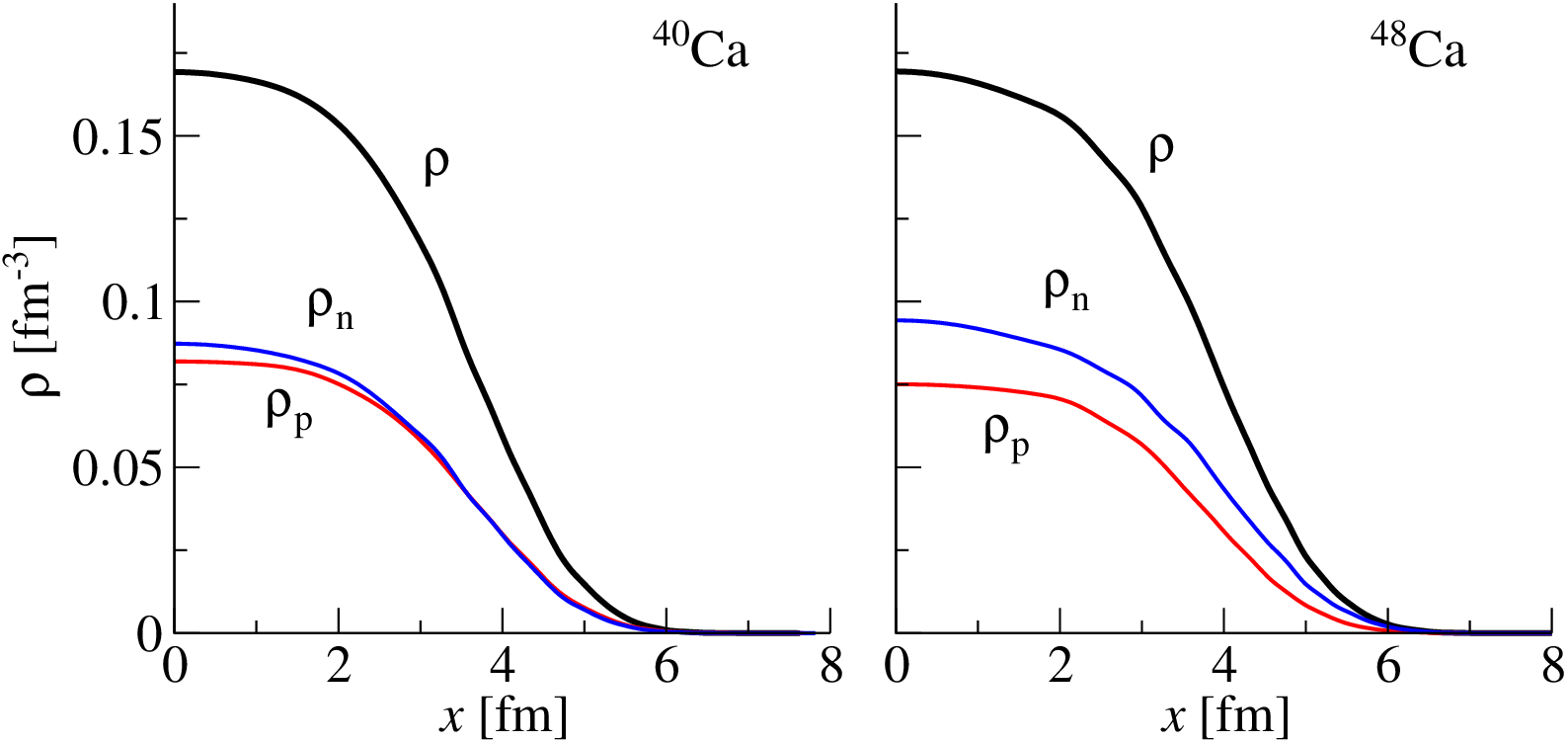}
\end{center}\caption
{
	Density profiles calculated for $^{40}$Ca and $^{48}$Ca using the BLOB
model with the SAMi31 interaction. The proton and neutron distributions overlap in $^{40}$Ca,
while they exhibit a neutron skin in $^{48}$Ca.
}
\label{fig2}
\end{figure}
%
%
%

%
%
\begin{figure}[]\begin{center}
	\includegraphics[angle=0, width=1\textwidth]{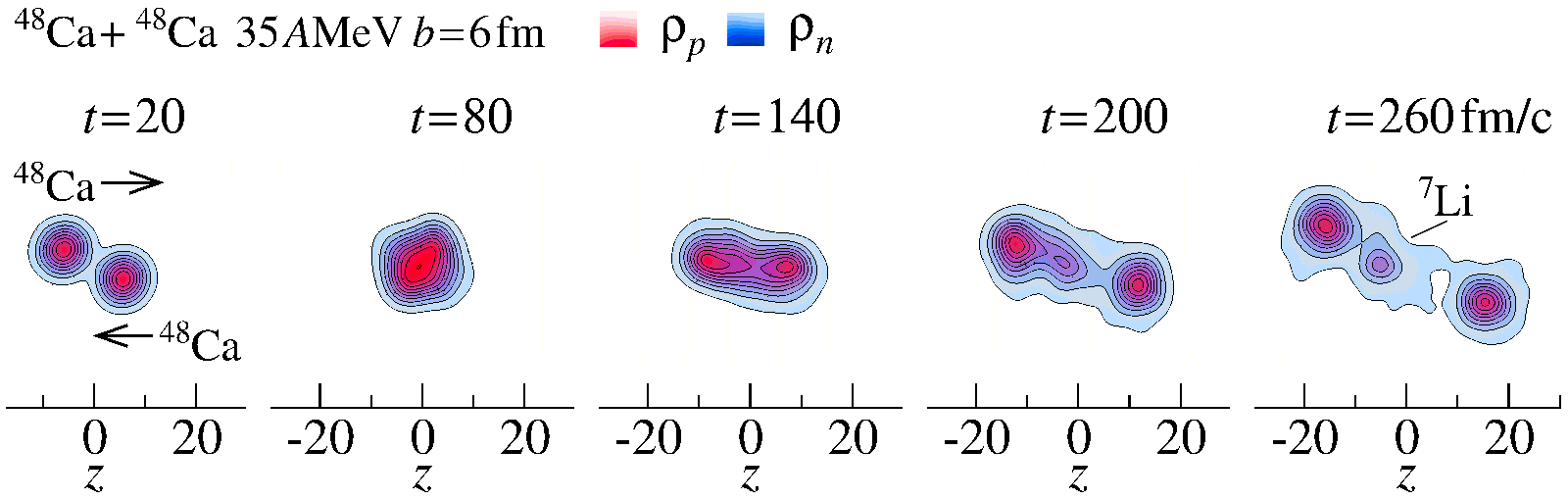}
\end{center}\caption
{
	Time evolution of the neutron and proton density combined (a predominant red and blue colour indicates local proton and neutron excess, respectively) in the system $^{48}$Ca$+^{48}$Ca at 35$A$MeV and $b=6$ fm. 
}
\label{fig3}
\end{figure}
%
%
%
%
%
\begin{figure}[]\begin{center}
	\includegraphics[angle=0, width=1\textwidth]{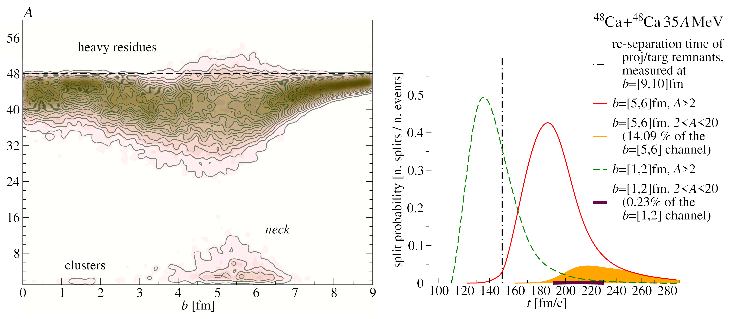}
\end{center}\caption
{
	Left panel. Survey of residue production in the system $^{48}$Ca$+^{48}$Ca at 35$A$MeV as a function of the impact parameter $b$.
	Semi-peripheral configurations, around $b=5$-to-$6$ fm present the largest rate of fragments originating from the neck breakup.
	Right panel. Probability of splits as a function of time for given impact-parameter intervals. See text.
}
\label{fig4}
\end{figure}

Isospin transport has been widely investigated in heavy-ion collisions using a variety of experimental setups and relying on several observables, from isotopic production to cinematic correlations~\cite{Piantelli2002,Galichet2009,DeFilippo2012,Barlini2013,Jedele2017,Camaiani2021,Ciampi2022}.
	In order to isolate the transport processes related to the neck, and to avoid competing mechanisms like the sideways emissions, we focus on the system Ca$+$Ca at 35$A$MeV.
	This system has recently been the subject of an experimental campaign at Ganil with the VAMOS-INDRA setup~\cite{Fable2022a,Fable2022b}.
	Actually, such system is not maximising the fragment production associated to the neck rupture but, interestingly, it is positioned at the threshold of such process, where binary and ternary channels compete.

In this study, we employ recent SAMi~\cite{Roca-Maza2012, Roca-Maza2013} Skyrme interactions, specifically tested on nuclear-matter properties and collective motion in neutron-rich nuclei~\cite{Zheng2016, Burrello2019, Shvedov2025}.
	For the present analysis, we further restrict to the SAMi31 interaction.
In fig.~\ref{fig2} we compare the resulting density profiles of isospin-symmetric $^{40}$Ca, and neutron-rich $^{48}$Ca calculated in the initialisation stage of the  simulation.
	As expected, $^{48}$Ca displays the presence of a neutron skin which is also related to an enhanced neutron availability to build neutron currents and to trigger isospin transport.

In the following, we focus on the neutron-rich system $^{48}$Ca$+^{48}$Ca at 35$A$MeV.
Fig.~\ref{fig3} tracks the corresponding neutron and proton density distributions for one selected event characterized by a semi-peripheral impact parameter of 6 fm; the local neutron excess $\rho_n/\rho$ is marked with blue shades. 
	It can be observed that a neck formation develops progressively at mid-rapidity within a low-density neutron-rich environment and separates as a $^{7}$Li nucleus.

As a global survey of global isoscalar observables, the left panel of fig.~\ref{fig4} investigates the residue production related to the neck breakup as a function of the impact parameter.
The process results significant for semi-peripheral collisions.
	The right panel of fig.~\ref{fig4} presents the corresponding probability of fragment separation as a function of time for specific choices of impact-parameter intervals.
	Peripheral collisions around $b=9$-to-$10$ fm determine binary channels where the projectile and target remnant re-separate around 150 fm/c. 
	Central collisions favour an earlier production of fragments while semi-peripheral collisions favour later times. 
	The production of intermediate-mass fragments (orange shaded area) is a small but significant fraction of the $b=5$-to-$6$ fm selection and it is negligible in the $b=1$-to-$2$ fm selection.

\section{Tracking isospin dynamics through mean-field ripples}

%
%
\begin{figure}[!]\begin{center}
	\includegraphics[angle=0, width=1\textwidth]{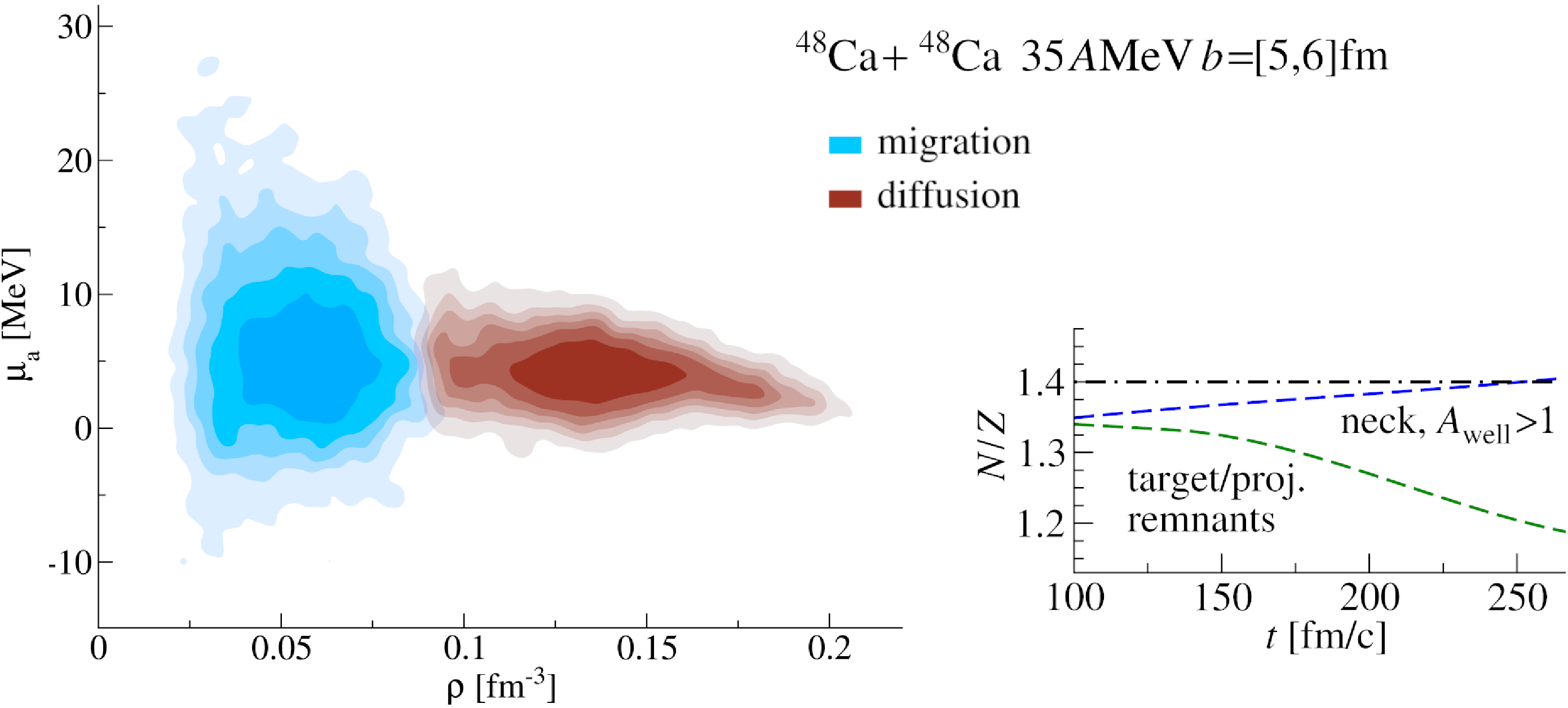}
\end{center}\caption
{
	Analysis of mean-field ripples.
	Left panel. Asymmetry chemical potential as a function of nuclear density associated to migration and diffusion contributions. See text.
	Right panel. Time evolution of the neutron-to-proton ratio of fragment precursors developing along the neck compared to the target and projectile remnants. 
}
\label{fig5}
\end{figure}

To go one step farther in the microscopic investigation of isospin transport, instead of merely tracking matter and density evolution, we rather track mean-field ripples.
	In this analysis (detailed in ref.~\cite{Napolitani2026_b}), mean-field ripples are density basins where favourable conditions for isospin transport hold.
	Completely dissociated from the typical phase-space stochastic fluctuations induced by the Boltzmann-Langevin treatment, they persist in time, generally acting as neutron or proton current attractors and eventually becoming precursors of nuclear clusters and fragments.
	
	The left panel of fig.~\ref{fig5} presents the analysis of mean-field ripples to extract the asymmetry chemical potential as a function of nuclear density.
	By further considering the thermodynamic environment of these ripples, some of those can be associated to specific transport processes like, for instance, isospin migration and isospin diffusion.
	It can be inferred that a process of diffusion is present in the $^{48}$Ca$+^{48}$Ca system close to saturation density.
	Since the mid-rapidity region experiences a continuous drop in density, the diffusion process should affect the collision since its early stage, due to local isospin asimmetries.
	Later on, a significant contribution from migration emerges at low density, associated to large positive values of the asymmetry chemical potential and signalling the arising of neutron currents.
	The right panel of fig.~\ref{fig5} completes the scenario, indicating that the ripples found throughout the neck gain a progressively larger neutron-to-proton ratio as a function of time, while the projectile and target remnants follow the opposite evolution.

\section{concluding remarks}

Thanks to an advanced description of the mean field in the BLOB approach where we can isolate and characterise ripples in their associated thermodynamic environment, we are able to follow the onset of isospin transport processes.
	Throughout the evolving density landscape, we could track and distinguish diffusion and migration in the $^{48}$Ca$+^{48}$Ca system.
	In particular, we could situate these two processes in time and density, evaluate their strength and associated consequences on the residue production.
	In prospective, such approach could improve the interpretation of new experimental results from dissipative heavy-ion collisions with exotic beams.

\acknowledgments
Research was conducted under the auspices of the International Research Network (IRN) FENMTO.

\end{document}